\documentclass[onecolumn, amsmath,amssymb]{revtex4}

\usepackage{graphicx}
\usepackage{dcolumn}
\usepackage{bm}
\usepackage{amsmath}
\usepackage{graphicx,xcolor}

\begin{document}

\title{Renormalized transport coefficients and entropy production rates \\
\vspace{0.1cm}
of binary active fluids}

\vspace{0.4cm}
\author{Takao Ohta\footnote{email:takaoohta1949@gmail.com}}
\address{Center for Integrative Medicine and Physics, Kyoto University, Kyoto 606-8502 Japan }

\date{\today}

\begin{abstract}
We study statistical dynamics of a fluid mixture of passive and active components. Effects of the active stress are investigated on the transport coefficients that are renormalized by the nonlinear hydrodynamic interactions. It is shown that the violation of the Green-Kubo relations generally has no simple relation with entropy production rate unless a special condition is imposed among the relaxation rates of the kinetic variables.

\end{abstract}


\maketitle

\section{Introduction}

The purpose of the present paper is to explore the statistical dynamics of a non-equilibrium system that obeys a set of field-theoretic Langevin equations with hydrodynamic interactions. To the author's knowledge, this type of systems has not been studied extensively with a few exceptions.  Nardini {\it et al} have investigated the response property of their active model H \cite{Cates}. The linear response functions have been introduced under small perturbation of the strength of terms that make the system non-equilibrium. They have shown that the violation of the linear response theory is related with entropy production rates, which is a generalized version of the Harada-Sasa relation \cite{Harada, Harada2}. 

Recently Golestanian has studied colloid suspensions in a nonequilibrium state such that each particle is subjected to individual force and multiplicative noises, the latter of which originates  from the hydrodynamic interactions mediated by the surrounding fluid \cite{Golestanian}. It is shown that if appropriate response function and correlation function are introduced, the Harada-Sasa relation recovers. 

We make analysis of a set of kinetic equations for fluid mixtures of passive and active components. Both are nanoscale in  size and the active one has an ability of random self-propulsion. Therefore our model equations are model H \cite{HH, Kawasaki} coupled with the active stress, which was introduced by Ramaswamy {\it et al} \cite{Ramaswamy1, Ramaswamy2}. Lau and Lubensky have derived and studied a full set of kinetic equations for binary active fluids 
\cite{Lubensky}.  
We 
introduce 
a simplified version focusing on the nonlinear hydrodynamic interactions that are relevant to critical anomaly of transport coefficients when the active stress is absent \cite{Kawasaki}. 

We aim to clarify the relation between entropy production rates and the renormalized transport coefficients. As mentioned above, no systematic theory has been developed for this purpose.
Hence
we calculate these quantities explicitly by a perturbation expansion to deduce the relationships between them. 
The renormalized mobility and shear viscosity are evaluated up to the first order of the strength of the active stress, which acts as colored noise in our model system. The deviation from the Green-Kubo relations is obtained and compared with entropy production rates. We investigate the conditions under which a simple relation holds  between them.

In section II, we explain the model equations, and in section III, calculate the equal-time correlation functions in the non-equilibrium steady state. In section IV, we derive the mobility and deviation from the Green-Kubo relation up to the leading order of the hydrodynamic interactions while the same analysis is carried out for the shear viscosity in section V. Entropy production rates both for the concentration field and velocity field are derived and compared with the violation of the Green-Kubo relations in section VI. Section VII is devoted to discussion. The technical details are described in Appendices such as the procedure of deriving the various correlation functions in Appendix A, some properties of the concentration correlation in Appendix B, derivation of the mobility and  of the shear viscosity in Appendices C and D, respectively, and the derivation of entropy production rate for the velocity field in Appendix E.

\section{Kinetic equations}

We introduce a set of kinetic equations for binary active fluids. One of the components is passive whereas the other is active such that each constituent undergoes self-propulsion while energy is hypothetically injected 
to maintain the system in a stationary non-equilibrium state.
  As a set of basic variables, we choose the local concentration of active components $c(\vec{r}, t)$, the local average velocity of the two components $v^{\alpha}(\vec{r}, t)$, and the active stress $Q^{\alpha \beta}(\vec{r}, t)$. 
In contrast to ref. \cite{Lubensky} where the active particles are rode-shape, hence $Q^{\alpha \beta}(\vec{r}, t)$  has a meaning of the nematic order parameter as well as the active stress, we consider the case that each active constituent is spherical, and that self-propulsion has a specific direction in the coordinates fixed to the particle.

  The active stress occurs due to dipole forces that each active component exerts on the surrounding medium and is defined by \cite{Ramaswamy1, Ramaswamy2}
\begin{eqnarray}
Q^{\alpha \beta} =- w(n^{\alpha} n^{\beta} - \frac{\delta_{\alpha \beta}}{3}),
\label{eq:Q} 
\end{eqnarray}
where $w$ is a constant and $\vec{n}$ is unit vector parallel to the dipole force. The system is governed by the following equations
\begin{eqnarray}
\frac{\partial c}{\partial t} + \nabla^{\alpha}(v^{\alpha}c) &=& \lambda_0 \nabla^2 \frac{\delta F}{\delta c}+\zeta_c(\vec{r}, t),
\label{eqc} 
\end{eqnarray}
\begin{eqnarray}
\frac{\partial v^{\alpha}}{\partial t} - \Big[\nabla^{\beta}\sigma_{\alpha \beta}\Big]^{\bot} - \Big[\nabla^{\beta} Q^{\alpha \beta}\Big]^{\bot} &=&
\eta_0\nabla^2v^{\alpha} + \Big[\zeta_v^{\alpha}(\vec{r}, t)\Big]^{\bot},
\label{eqv}  
\end{eqnarray}
\begin{eqnarray}
\frac{\partial Q^{\alpha \beta}(\vec{r}, t)}{\partial t} &=&
- \int d\vec{r}'  \kappa(\vec{r} -\vec{r}') Q^{\alpha \beta} (\vec{r}', t) + \zeta_Q^{\alpha \beta}(\vec{r}, t),
\label{eqQ} 
\end{eqnarray}
where the repeated indices imply summation and
\begin{eqnarray}
\nabla^{\beta}\sigma_{\alpha \beta} &=& - \nabla^{\beta}\Big((\nabla^{\alpha}c)( \nabla^{ \beta}c)\Big)
= ( \nabla^{\alpha}c) \frac{\delta F}{\delta c}.
\label{gstress}\\
F\{c\} &=&\frac{1}{2} \int d\vec{r} \Big[ (\vec{\nabla c})^2 +\frac{1}{\xi^2} c^2\Big],
\label{eqfree} 
\end{eqnarray}
with $\xi$ the correlation length. 
The second equality in (\ref{gstress}) will be useful to identify the renormalized mobility discussed in section IV.
The system contacts a heat bath to keep the temperature $T$ uniform and constant.
Throughout this paper we put $k_BT=1$ with $k_B$ the Boltzmann's constant and the density of fluid $\rho=1$. We impose the incompressibility condition, $\nabla^{\alpha}v^{\alpha}=0$.  
The symbol $[~~]^{\bot}$ in eq. (\ref{eqv}) means the transverse part.
The coefficients $\lambda_0$ and $\eta_0$ are the bare mobility and bare shear viscosity, respectively.
We have assumed, for simplicity, that all the dissipative terms on the right hand side of each kinetic equation are linear.

The last term in eqs. (\ref{eqc}), (\ref{eqv}) and (\ref{eqQ}) is Gaussian random noise with zero mean and 
\begin{eqnarray}
\langle \zeta_c(\vec{r}, t)\zeta_c(\vec{r}', s) \rangle &=& 2\lambda_0 \nabla^{\alpha}  \nabla'^{\alpha} \delta(\vec{r}-\vec{r}')  \delta(t-s),
\label{eqzetac}\\
\langle \zeta_v^{\alpha}(\vec{r}, t)\zeta_v^{\beta}(\vec{r}', s) \rangle &=& 2\eta_0 \Big[\delta_{\alpha \beta}\nabla^{\gamma}  \nabla'^{\gamma}  - \nabla^{\alpha} \nabla'^{\beta} \Big] \delta(\vec{r}-\vec{r}')  \delta(t-s),
\label{eqzetav}\\
\langle \zeta^{\alpha \beta}_Q(\vec{r}, t)\zeta^{ \gamma \delta}_Q(\vec{r}', s) \rangle &=& 2\gamma  \mathcal{L}_{\alpha \beta \gamma \delta}  \delta(\vec{r}-\vec{r}')  \delta(t-s),
\label{eqzetaQ}
\end{eqnarray}
where the fourth rank tensor $\mathcal{L}_{\alpha \beta \gamma \delta}$ is necessary because $Q^{\alpha \beta}$ is traceless  \cite{Lubensky};
\begin{eqnarray}
\mathcal{L}_{\alpha \beta \gamma \delta} =\delta_{\alpha  \gamma } \delta_{\beta \delta} +
\delta_{\alpha  \delta } \delta_{\beta  \gamma} -\frac{2}{3} \delta_{\alpha  \beta} \delta_{\gamma \delta} .
\label{eqL}
\end{eqnarray}
The positive constant $\gamma$  is a measure of the strength of active stress fluctuations. It has no relation generally with the relaxation rate $\kappa(\vec{r})  (>0) $ in eq. (\ref{eqQ}) since 
$\gamma$ comes from active fluctuations \cite{Ramaswamy2}.  We emphasize that the parameter $\gamma$ plays a central role in the present theory. If it is absent, the active stress tensor vanishes asymptotically in time in eq. (\ref{eqQ}) so that the set of eqs. (\ref{eqc}) and (\ref{eqv}) reduces to model H. 

Hereafter we mainly use the Fourier components defined by
\begin{eqnarray}
A_{\vec{q}}  &=& \int d\vec{r} A(\vec{r})~e^{i\vec{q}\cdot \vec{r}},
\label{Fq}\\
A({\vec{r}})  &=&\int_{\vec{q}} A_{\vec{q}} ~e^{-i\vec{q}\cdot \vec{r}},
\label{IFq}
\end{eqnarray}
where $\int_{\vec{q}} =\int d{\vec{q}}/(2\pi)^3$.

It is convenient to introduce the new variable
\begin{eqnarray}
h^{\alpha}_{\vec{q}}(t)=P_{\vec{q}}^{\alpha \beta}(iq^{\gamma})  Q_{\vec{q}}^{\beta \gamma}(t),
\label{h}
\end{eqnarray}
where
\begin{eqnarray}
P_{\vec{q}}^{\alpha \beta}= \delta_{\alpha \beta} - \frac{q^{\alpha} q^{ \beta}}{q^2}.
\label{P}
\end{eqnarray}
This satisfies
\begin{eqnarray}
P_{\vec{q}}^{\alpha \beta}q^{\alpha}=0.
\label{P0}
\end{eqnarray}
From eq. (\ref{eqQ})  we find that   $ h^{\alpha}_{\vec{q}}(t)$   obeys
\begin{eqnarray}
\frac{\partial h^{\alpha}_{\vec{q}}(t)}{\partial t}=-\kappa(\vec{q}) h^{\alpha}_{\vec{q}}(t) +   \rho^{\alpha}_{\vec{q}}(t)  .
\label{eqh}
\end{eqnarray}
The correlation of the noise $ \rho^{\alpha}_{\vec{q}}(t)  $ is given from eq. (\ref{eqzetaQ}) by
\begin{eqnarray}
\langle \rho^{\alpha}_{\vec{q}}(t)   \rho^{\beta}_{ -\vec{q}}(s) \rangle &=& 2\gamma  P_{\vec{q}}^{\alpha \beta}  q^2 \delta(t-s).
\label{eqzetah}
\end{eqnarray}
In this derivation the formula (\ref{Formula2}) in Appendix A has been utilized. 

There are three relaxation rates in the system
\begin{eqnarray}
\Gamma_c(q)  &=& \frac{\lambda_0q^2}{\chi_q^c},
\label{eqRexC}\\
\Gamma_v(q)  &=& \eta_0q^2,
\label{eqRexV}\\
\Gamma_{Q}(q) &=& \kappa(q ) = q^2 + a^{-2},
\label{eqRexQ}
\end{eqnarray}
where $\chi_q^c$ is the equilibrium correlation function of concentration fluctuations shown in eq. (\ref{ceq}) below. Since the active stress is a non-conserved quantity, the relaxation rate $\kappa(q)$ does not vanish  in the limit $q \rightarrow 0$ and put  $\kappa(0) = 1/a^2$  with $a$ a microscopic length.
Throughout this paper, we assume that
\begin{eqnarray}
\Gamma_v(q)  \gg \Gamma_c(q).
\label{RexVC}
\end{eqnarray}

The set of equations (\ref{eqc}), (\ref{eqv}) and (\ref{eqQ}) is a simplified version of those derived in re. \cite{Lubensky}.  
Due to the simplification, it turns out that the active stress in eq. (\ref{eqv}) plays a role of colored noises. Several studies have been conducted recently on field theoretic models  without hydrodynamic interactions driven by colored noises. Those are motivated from a view point of critical phenomena in non-equilibrium steady states \cite{Paoluzzi16, Maggi}. Entropy production rate of model A (the time-dependent Ginzburg-Landau equation for a non-conserved order parameter) with colored noises has also been computed \cite{Paoluzzi22}.
As emphasized in Introduction, we focus on the hydrodynamic nonlinearities $\nabla^{\alpha}(v^{\alpha}c)$  in eq. (\ref{eqc}) and  $\nabla^{\beta}\sigma_{\alpha \beta}$ in eq.  (\ref{eqv}) since these are mostly relevant to renormalization of the transport coefficients. 
Other nonlinear terms such as $v^{\gamma}\nabla^{\gamma}Q^{\alpha \beta}$ and $-\nabla^{\beta}(\delta c Q^{\alpha \beta})$ with $\delta c$ the fluctuating part of $c$ have been omitted in eqs. (\ref{eqQ})  and  (\ref{eqv}) respectively.
Our primary interest is the relation between the violation of the Green-Kubo relations for the renormalized quantities and entropy production rates.

\section{Correlation functions in the steady state}

 Since the hydrodynamic interactions in eqs. (\ref{eqc}) and (\ref{eqv}) do not affect any equilibrium property, we readily obtain  the correlation functions in thermal equilibrium  $\langle.....\rangle_{eq}$ 
\begin{eqnarray}
\langle c_{\vec{q}} c_{-\vec{q}}\rangle_{eq} \equiv \chi^e_{q} = \frac{1}{q^2+ \xi^{-2}} ,
\label{ceq}
\end{eqnarray}
\begin{eqnarray}
\langle v^{\alpha}_{\vec{q}} v^{\beta}_{-\vec{q}}\rangle_{eq} \equiv \psi(\vec{q})_e^{\alpha \beta}= P_{\vec{q}}^{\alpha \beta}.
\label{veq}
\end{eqnarray}
From linear eqs. (\ref{eqQ}) and (\ref{eqh}), the steady state correlations $\langle.....\rangle_{st}$ are obtained, respectively, as
\begin{eqnarray}
\langle Q^{\alpha \beta}_{\vec{q}} Q^{\gamma \delta}_{-\vec{q}}\rangle_{st} = \frac{\gamma}{\kappa(q)}\mathcal{L}_{\alpha \beta \gamma \delta},
\label{Qeq}
\end{eqnarray}
and 
\begin{eqnarray}
\langle h^{\alpha}_{\vec{q}} h^{\beta}_{-\vec{q}}\rangle_{st} = P^{\alpha \beta }_{\vec{q}} q^2  \langle Q^{xy}_{\vec{q}} Q^{xy}_{-\vec{q}}\rangle_{st}.
\label{hhcor}
\end{eqnarray}

Now we derive the equal-time correlation functions for $c$ and $\vec{v}$ in the non-equilibrium steady state.  
Throughout the present paper, we employ the Stratonovich calculus. 
The details are given in Appendix A. 
Equation (\ref{eqCorC}) with eq. (\ref{cgcg2}) gives us the closed equation for the correlation function of concentration fluctuations $\chi^{st}_{\vec{q}}  =\langle c_{\vec{q}}  c_{-\vec{q}}  \rangle_{st}$, that reads
\begin{eqnarray}
 \chi^{st}_{\vec{q}}- \chi^{e}_{\vec{q}} &=& \frac{ q^{\alpha} q^{\beta}}{ \Gamma^R_c(\vec{q}) }         \int_{\vec{k}} 
\chi^{st}_{\vec{q}-\vec{k}}         
\langle h^{\alpha}_{\vec{k}}  h^{\beta}_{-\vec{k}}  \rangle_{st} 
 \frac{1}{(\eta_0k^2)^2} \frac{1}{ \Gamma^R_c(\vec{q})+\Gamma^R_c(\vec{q}-\vec{k}) + \kappa(\vec{k})},
\label{CorC}
\end{eqnarray}
where $\Gamma^R_c(\vec{q})$ is the renormalized relaxation rate shown by (\ref{Renorc}).
If $\kappa(q) \gg \Gamma^R_c(\vec{q}) $ holds, e.g., near the critical point, this is approximated as
\begin{eqnarray}
 \chi^{st}_{\vec{q}}- \chi^{e}_{\vec{q}} &=& \frac{ q^{\alpha} q^{\beta}}{ \Gamma^R_c(\vec{q}) }         \int_{\vec{k}} 
\chi^{st}_{\vec{q}-\vec{k}}         
\langle h^{\alpha}_{\vec{k}}  h^{\beta}_{-\vec{k}}  \rangle_{st} 
 \frac{1}{(\eta_0k^2)^2  \kappa(\vec{k})}.
\label{CorCa}
\end{eqnarray}

In Appendix B, it is shown that the first order correction defined by
\begin{eqnarray}
\delta \chi_{\vec{q} }=  \frac{ \chi^{st}_{\vec{q}}}{ \chi^{e}_{\vec{q}}} - 1 
\label{Defdelta}
\end{eqnarray}
exhibits the asymptotic behaviors 
\begin{eqnarray}
 \delta \chi(q)  &=& \frac{3 \hat{\gamma} }{2 }    ~~~  \mathrm{for}~~~ q \rightarrow 0,
 \label{deltss}
\end{eqnarray}
and
\begin{eqnarray}
 \delta \chi(q)  &=& \frac{2 \hat{ \gamma} }{ \pi   qa}      ~~~  \mathrm{for}~~~ q \rightarrow \infty,
 \label{deltgg}
\end{eqnarray}
where we have introduced a dimensionless constant 
\begin{eqnarray}
 \hat{ \gamma}    = \frac{a^4 \gamma}{\eta_0}.
 \label{hatgamma}
\end{eqnarray}
This is the smallness parameter in the expansion in terms of the stress tensor.
We note that the correlation length $\xi$ does not appear in these expressions.
These behaviors imply that the integration over $\vec{k}$ in  (\ref{CorCa}) is convergent and    the correction does not dominate  $\chi^{e}_{\vec{q}}$ in the whole region of $0 <q < \infty$.   Therefore the critical anomaly obtained in the thermal  equilibrium condition is not affected by the existence of the active stress up to its leading order. 

Similarly the equal-time correlation function for velocity fluctuations $\langle v^{\alpha}_{\vec{k}}  v^{\beta}_{-\vec{k}}  \rangle_{st} \equiv  \psi(q)^{\alpha \beta}_{st} $  reads
\begin{eqnarray}
\psi(q)^{\alpha \beta}_{st} - \psi(q)^{\alpha \beta}_{e} =
\frac{\langle h^{\alpha}_{\vec{q}}h^{\beta}_{-\vec{q}}\rangle_{st}}
{\eta_0 q^2[\eta_0 q^2+\kappa(q)]}.
\label{Corv}
\end{eqnarray}
The derivation is described at the last part of Appendix A.
Equation (\ref{Corv}) has no coupling among the different  Fourier modes. This comes from the property that both eqs. (\ref{eqv}) and (\ref{eqQ})  are linear when the passive stress tensor is ignored,
which is allowed since (\ref{Corv}) is of the order of $\hat{\gamma}$.

\section{Mobility and deviation from Green-Kubo relation}

The renormalized nonlocal mobility in the steady state is derived in Appendix C.  As long as the mesoscopic contribution is concerned, this is equivalent with the mobility obtained from its definition. 
\begin{eqnarray}
\langle j^{\alpha}(\vec{r}, t) \rangle_{st}&=& \int d\vec{r}' \lambda(\vec{r}-\vec{r}') \nabla^{\alpha} X(\vec{r}', t)|_{ex},
\label{DefM}
\end{eqnarray}
where $j^{\alpha}(\vec{r}, t) = c(\vec{r}, t)v^{\alpha}(\vec{r}, t)$ is the concentration current and
\begin{eqnarray}
X(\vec{r}, t)  =  \frac{\delta F}{\delta c(\vec{r}, t)}.
\label{X}
\end{eqnarray}
The symbol $\nabla^{\alpha} X(\vec{r}', t)|_{ex}$  supposes that the non-uniform thermodynamic force is imposed externally without specifying its $\vec{r}$-dependence to define the non-local mobility. 

Up to second order of the non-dissipative couplings, the renormalized part is evaluated in Appendix C as
\begin{eqnarray}
\lambda(q)_{\mathrm{Def}} = \frac{q^{\alpha}q^{\beta}}{q^2}\int_{\vec{k}} T^{\alpha \beta}_{\vec{k}}\chi^{st}_{\vec{q}-\vec{k}},
\label{Rmob2}
\end{eqnarray}
with the Oseen tensor
\begin{eqnarray}
T^{\alpha \beta}_{\vec{q}}  &=& \frac{P^{\alpha \beta}_{\vec{q}} }{\eta_0q^2}.
\label{Oseen}
\end{eqnarray}
The concentration correlation $\chi^{st}_{\vec{k}}$ is the solution of eq. (\ref{CorC}).  Since the critical singularity of concentration fluctuations is not changed by the active stress as mentioned above, the anomaly of the mobility in the steady state should be the same as that in thermal equilibrium.

Next, we calculate the correlation function that appears in the Green-Kubo relation for the mobility.
\begin{eqnarray}
\lambda(\vec{r})_{\mathrm{GK}} &=& \int_{0}^{\infty} dt  C^{zz}(\vec{r}, t),
\label{GKc}
\end{eqnarray}
where
\begin{eqnarray}
 C^{zz}(\vec{r}, t) &=&\langle c(\vec{r}, t)v^z(\vec{r}, t)  c(\vec{0}, 0)v^z(\vec{0}, 0)    \rangle_{st} \nonumber \\
& \approx& \langle c(\vec{r}, t) c(\vec{0}, 0)\rangle_{st} \langle  v^z(\vec{r}, t) v^z(\vec{0}, 0)    \rangle_{st}.
\label{CC}
\end{eqnarray}
The current is assumed to be in the $z$-direction.
Evaluation of  the Fourier components $C^{\alpha \beta}_{\vec{q} \omega}$ is    given in Appendix C. 
Equation (\ref{mobGK}) may be written as
\begin{eqnarray}
\lambda(q)_{\mathrm{GK}} &=& \lambda(q)_{\mathrm{Cor}} + \delta \lambda (q),
\label{mob1}
\end{eqnarray}
where
\begin{eqnarray}
 \lambda(q)_{\mathrm{Cor}} &=&  \frac{q^{\alpha} q^{\beta}}{q^2}
  \int_{\vec{k}}  \frac{ \chi^{st}_{\vec{q}-\vec{k}}}{\eta_0 k^2} \psi(\vec{k})^{\alpha \beta}_{e}   ,
\label{mob2}
\end{eqnarray}
\begin{eqnarray}
\delta \lambda (q)&=&  \frac{q^{\alpha} q^{\beta}}{q^2}
 \int_{\vec{k}}  \frac{ \chi^{st}_{\vec{q}-\vec{k}}}{(\eta_0 k^2)^2} \frac{\langle h^{\alpha}_{\vec{k}}h^{\beta}_{-\vec{k}}\rangle_{st}}{ \kappa(k)}        ,
\label{mob4}
\end{eqnarray}
It should be noted that (\ref{mob4}) is obtained in the limit $\omega \rightarrow 0$ of the dynamic correlation in the frequency domain as (\ref{mobGK}).
It is easily shown from (\ref{veq}) and (\ref{Oseen})  that $\lambda(q)_{\mathrm{Def}} = \lambda(q)_{\mathrm{Cor}} $. 
In the limit $\xi a \gg 1$, we apply the approximation $\kappa(k) \approx a^{-2}$ so that
(\ref{mob4}) can be evaluated  as 
\begin{eqnarray}
\delta \lambda (q)&=& \hat{\gamma} \lambda_e^R(q) + O(\hat{\gamma}^2),
\label{mob5}
\end{eqnarray}
where $\lambda_e^R(q)$ is given by (\ref{mob6}) together with its asymptotic behaviors (\ref{Lambdaasy1}) and (\ref{Lambdaasy2}) in Appendix B.

\section{Shear viscosity and deviation from Green-Kubo relation}

The nonlocal shear viscosity $\eta(\vec{r})$ in an isotropic system is defined through 
\begin{eqnarray}
\langle\sigma(\vec{r})_{\alpha \beta}\rangle_{st} &=& - \int d\vec{r}' \eta(\vec{r}-\vec{r}') A(\vec{r}')^{\alpha \beta}|_{ex},
\label{defeta}
\end{eqnarray}
where $A^{\alpha \beta}= \nabla^{\alpha}v^{\beta} +\nabla^{\beta}v^{\alpha}$.
The procedure to calculate the  renormalization of the shear viscosity is described in Appendix D.   Up to  second order of the hydrodynamic interactions, we have 
\begin{eqnarray}
\eta^R (q) = \eta_0  + \eta(q)_{\mathrm{Def}} ,
\label{Rvis}
\end{eqnarray}
where
\begin{eqnarray}
\eta(q)_{\mathrm{Def}} \delta_{\alpha \beta} &=& \frac{1}{q^2}  \int_{\vec{k}}    \frac{ U^{\alpha \beta}_{\vec{q}, \vec{k}}    \chi^{st}_{\vec{q}-\vec{k}}\chi^{st}_{\vec{k}}}{\Gamma^R_c(\vec{q} - \vec{k}) + \Gamma^R_c(k)},
\label{vis1}
\end{eqnarray}
with
\begin{eqnarray}
 U^{\alpha \beta}_{\vec{q}, \vec{k}}  = 2 P^{\alpha \gamma}_{\vec{q}} k^{\beta} k^{\gamma}(\vec{q}\cdot\vec{k})^2.
\label{U}
\end{eqnarray}
Equation (\ref{aveO1}) in Appendix D and the fact that $q^{\beta}v^{\beta}_{\vec{q}} =0$ imply that the right hand side of (\ref{vis1}) has a factor $\delta_{\alpha \beta}$.
In the spirit of a self-consistent approximation we have replaced the bare relaxation rate $\Gamma_c(q)$ by the renormalized one $\Gamma^R_c(q)$.

On the other hand, the correlation function of stress tensor fluctuations gives us
\begin{eqnarray}
\eta(q)_{\mathrm{GK}} &=& \eta(q)_{\mathrm{Cor}} + \delta \eta (q),
\label{etaGK}
\end{eqnarray}
where
\begin{eqnarray}
\eta(q)_{\mathrm{Cor}} &=&
 \int_0^\infty dt  \langle (\sigma^{xy}_{\vec{q}}( t)\sigma^{xy}_{-\vec{q}}( 0)\rangle_{st},
\label{etaCor}\\
\delta \eta (q)&=&
\int_0^\infty dt \langle Q^{xy}_{\vec{q}}(t) Q^{xy}_{-\vec{q} }(0)\rangle_{st}.
\label{deltaeta}
\end{eqnarray}
The cross correlation  between $\sigma^{xy}$ and $Q^{xy}$ does not appear up to the leading order. 
As shown in Appendix D, $ \eta(q)_{\mathrm{Cor}}$ is given explicitly  by
\begin{eqnarray}
\eta(q)_{\mathrm{Cor}}  &=& 2 \int_{\vec{k}}  (k^x)^2 (q^y-k^y)^2  \frac{  \chi^{st}_{\vec{q}-\vec{k}}\chi^{st}_{\vec{k}}}{\Gamma^R_c(\vec{q} - \vec{k}) + \Gamma^R_c(k)}.
\label{visCor2}
\end{eqnarray}
We verify in Appendix D that $ \eta(q)_{\mathrm{Cor}}= \eta(q)_{\mathrm{Def}}$. 
Therefore, as expected, the violation of the Green-Kubo relation is caused by the active stress
\begin{eqnarray}
\delta \eta (q) 
&=&  \frac{1}{2} \lim_{\omega \rightarrow 0} \langle Q^{xy}_{\vec{q} \omega} Q^{xy}_{-\vec{q} -\omega}\rangle_{st}
=\frac{ 1}{\kappa(q)}\langle Q^{xy}_{\vec{q}} Q^{xy}_{-\vec{q} }\rangle_{st},
\label{eqvis3}
\end{eqnarray}
where $\langle Q^{xy}_{\vec{q} \omega} Q^{xy}_{-\vec{q} -\omega}\rangle_{st}$ is given by (\ref{CoQw}) in Appendix A.
The deviation  $\delta \eta (q)$    is, of course, zeroth order of the hydrodynamic interactions.

Because the critical singularity and nonlocality of the shear viscosity is very weak \cite{Halperin}, we have ignored $\eta(q)_{\mathrm{Def}}$ in the expressions of the steady state correlation functions in section III and the mobility in section IV.

\section{Entropy production rates}

Cates and his coworkers have formulated steady-state entropy production rate in a stochastic field theoretic model having both hydrodynamic interactions and dissipative couplings \cite{Cates}.
We apply their method to the model of binary active fluids governed by eqs. (\ref{eqc}), (\ref{eqv}) and (\ref{eqQ}).

It is useful to represent entropy production rate in terms of Fourier modes \cite{Cates, Loewen}, \cite{footnote}.
The random noises $\zeta_c$, $\zeta_v^{\alpha}$,  and $\zeta^{\alpha \beta}_Q$ given by (\ref{eqzetac}),  (\ref{eqzetav}), and (\ref{eqzetaQ}) respectively,  have no cross-correlations. Therefore entropy production rate consists of three parts associated with the respective variables.
\begin{eqnarray}
\dot{S}  = \int_{\vec{q}}\dot{S}(q)_c +\int_{\vec{q}}\dot{S}(q)_v  +\int_{\vec{q}}\dot{S}(q)_Q.
\label{epr0}
\end{eqnarray}
The noise $\zeta_c$ satisfies the fluctuation-dissipation relation. 
Taking this into account, $\dot{S}(q)_c$ can be represented as
\begin{eqnarray}
\dot{S}(q)_c &=&  \langle\Big(\frac{\partial  c_{\vec{q}}}{\partial t } +\int_{\vec{k}} ik^{\alpha}   c_{\vec{k}}  v^{\alpha}_{\vec{q}-\vec{k}} \Big) \Big( - \frac{ \delta F}{\delta c_{-\vec{q}}}\Big)\rangle_{st},
\label{epr1}
\end{eqnarray}
where $\lambda^R(q)$ is defined by (\ref{mobR}). Substituting eq. (\ref{eqc}) into (\ref{epr1}) yields
\begin{eqnarray}
\dot{S}(q)_c &=&  \lambda^R(q)q^2 \langle\Big(\frac{\delta F}{\delta c_{\vec{q}}} +\frac{ \delta \ln \mathcal{P}^c_{st}}{ \delta c_{\vec{q}}}    \Big) \frac{ \delta F}{\delta c_{-\vec{q}}}\rangle_{st},
\label{epr2}
\end{eqnarray}
where $\mathcal{P}^c_{st}$ is the steady state distribution 
\begin{eqnarray}
 \mathcal{P}^c_{st} = \mathcal{N}_c \exp \Big[ - \frac{1}{2} \int_{\vec{q}} \frac{c_{\vec{q}}c_{-\vec{q}} }{\chi^{st}_{\vec{q}}} \Big]
\label{Pstc}
\end{eqnarray}
with $\mathcal{N}_c$ a normalization constant.
In the derivation of (\ref{epr2}), we have employed the formula 
\begin{eqnarray}
\langle \zeta^c_{\vec{q}}(t)A_{-\vec{q}}(t) \rangle_{st}  &=& - \lambda^R(q) q^2 \langle \frac{\delta \ln \mathcal{P}^c_{st}}{\delta c_{\vec{q}}(t)  }  A_{-\vec{q}}(t) \rangle_{st},
\label{Axi}
\end{eqnarray}
where $A_{\vec{q}}(t)$ is an arbitrary function of $c_{\vec{q}}(t)$. The formula (not specific to  $c_{\vec{q}}(t)$) holds for Gaussian white noises with zero mean. See, e. g., refs.   \cite{Gardiner, Sekimoto}.

Substitution of  $\mathcal{P}^c_{st}$ into eq. (\ref{epr2}) leads to
\begin{eqnarray}
\dot{S}(q)_c &=&  \Gamma_c^R(q)  \chi^{st}_{\vec{q}}       \Big(\frac{1} {\chi^e_{\vec{q}}}  -  \frac{1} {\chi^{st}_{\vec{q}}}\Big).
\label{epr3}
\end{eqnarray}
Putting (\ref{CorC}) and (\ref{epr3}) together gives us
\begin{eqnarray}
\dot{S}(q)_c &=&   \frac{ q^{\alpha} q^{\beta}}{  \chi^{e}_{\vec{q} } }        \int_{\vec{k}} 
\chi^{st}_{\vec{q}-\vec{k}}         
\langle h^{\alpha}_{\vec{k}}  h^{\beta}_{-\vec{k}}  \rangle_{st} 
 \frac{1}{(\eta_0k^2)^2} \frac{1}{ \Gamma_c^R(\vec{q})+\Gamma_c^R(\vec{q}-\vec{k}) + \kappa(\vec{k})}.
 \label{eprC0}
\end{eqnarray}
Comparing this with (\ref{mob4}), one notes that there is no simple relation between the deviation from the Green-Kubo relation and entropy production rate associated with the concentration. 
However, if the relaxation rate $\kappa(q)$ is much larger than the other two, we find
\begin{eqnarray}
\dot{S}(q)_c  = \frac{ q^2}{\chi_q^e}~\delta \lambda (q).
\label{eprsym}
\end{eqnarray}
Entropy production rate  has a dimension of the relaxation rate. In fact eq. (\ref{eprsym}) is the same form as the relaxation rate given by eq. (\ref{eqRexC}) replacing $\lambda_0$ by $\delta \lambda (q)$. This can be made more explicit if we use (\ref{mob5}) as
\begin{eqnarray}
\dot{S}(q)_c  = \hat{\gamma}  \Gamma^R_{c,e}(q) + O(\hat{\gamma}^2).
\label{eprC}
\end{eqnarray}
with $\Gamma^R_{c,e}(q) = \lambda_e^R(q)q^2/\chi_q^e$.
The conditions that this relation holds are $\kappa(q) \gg \Gamma^{\alpha \beta}_v(q) \gg \Gamma_c(q)$ and $\xi \gg a$, in other words, the hydrodynamic limit near the critical point.

Calculations of $\dot{S}(q)_v$ is slightly involved as described in Appendix E.
Eq. (\ref{epr4}) gives
\begin{eqnarray}
\dot{S}(q)_v 
&=& \frac{ 2q^2}{\eta_0  q^2+\kappa(q)}\langle Q^{xy}_{\vec{q}} Q^{xy}_{-\vec{q} }\rangle_{st}
= \frac{ 2q^2 \kappa(q)}{\eta_0  q^2+\kappa(q)}\delta \eta(q).
 \label{eprV2}
\end{eqnarray}
This can also be written trivially in terms of  $\int_{\omega} \langle Q^{xy}_{\vec{q} \omega}Q^{xy}_{-\vec{q} -\omega}\rangle_{st}$.
We find in the limit $\kappa(q) \gg \eta_0 q^2$ that
\begin{eqnarray}
\dot{S}(q)_v  = 2q^2\delta \eta (q).
 \label{vis3}
\end{eqnarray}
 The velocity variable has two independent components under the incompressible condition. This is the origin of the multiplicative factor of 2 in (\ref{eprV2}).
 
Eq. (\ref{eqQ}) for $Q^{\alpha \beta}_{\vec{q}}$  or equivalently eq. (\ref{eqh})  for $h^{\alpha}_{\vec{q}}$  are linear and do not couple with the other two variables $c$ and $\vec{v}$. In this situation, it is easily shown that  the entropy production rate $\dot{S}(q)_Q$ vanishes identically.  

Now we discuss the reason why the active stress fluctuations should relax most rapidly to hold the relations (\ref{eprsym}) and (\ref{vis3}). We can confirm that this is a consequence of the fact that the active stress is the very origin of non-equilibrium.  
The deviation from the Green-Kubo relation for mobility is caused by the difference between the velocity variances in the steady state and in thermal equilibrium as (\ref{mob01}).
Thus the relaxation rates of $v^{\alpha}$ and $Q^{\alpha \beta}$ enter in the deviation as (\ref{mob4}).
On the other hand,
the entropy production rate associated with the concentration is caused by the difference
between the concentration variances in the steady state and in thermal equilibrium as (\ref{epr3}).
Note that this is mediated by the hydrodynamic term $v^{\alpha}\nabla^{\alpha}c$.
Hence the relaxation rate of $c$ as well as $v^{\alpha}$
and $Q^{\alpha \beta}$ enters as (\ref{eprC0}).
 This difference of the involved variables in the two quantities disappears in the large $\kappa(q)$ limit of the common variable $Q^{\alpha \beta}$. A similar argument can be applied to (\ref{vis3}). 

A remark is now in order. Recall that the deviations $\delta \lambda (q)$ and $ \delta \eta (q)$ are obtained in the limit $\omega \rightarrow 0$ of the dynamic correlations in the frequency domain. The integration of $\delta C^{\alpha \beta}_{\vec{q} \omega}$ over $\omega$ as (\ref{mobGK2}) is
unable to make a simple
 relationship with the entropy production rate (\ref{eprC0}) even in the limit $\kappa(q) \gg \Gamma^R_c(q)$.
This is a distinct difference from the previous theories \cite{Harada, Harada2, Cates, Golestanian} 
for Harada-Sasa-type relations
where the difference between the response function and the correlation function is integrated over frequency to compare with entropy production rates.

\section{Discussion}

We have investigated the transport coefficients of binary active fluids focusing on the nonlinear hydrodynamic interactions. The theory is valid up to first order of the active stress strength.  Violation of the Green-Kubo relations especially for the mobility is not connected, in a simple expression, with the corresponding entropy production rate. 

In the present framework the active stress makes the system non-equilibrium while the chemical potential gradient or the velocity gradient, both of which are independent of the active stress, are subjected to the system to calculate the transport coefficients. Therefore it may not be surprising that the results are different from those of refs. \cite{Harada, Harada2, Cates, Golestanian} where the strength of the non-equilibrium factors themselves 
such as the conjugate of the term that makes the system non-variational \cite{Cates}
is perturbed to get a response. 
Nevertheless, we have shown that if the relaxation rate of the active stress is predominant there is a simple relation as (\ref{eprsym}) and (\ref{vis3}) in the $\omega \rightarrow 0$ limit in the Fourier domain of the deviations from the Green-Kubo relations. 

It is worth noting that the relations (\ref{eprsym}) and (\ref{vis3}) are the same form as the relaxation rates (\ref{eqRexC}) and (\ref{eqRexV}) in such a way that the bare transport coefficients are replaced, respectively,  by their deviations as expected by a dimensional consideration.

\section*{Acknowledgments}
The author is grateful to Motomu Tanaka for his kind hospitality, 
and Jorge Vi\~{n}als for valuable comments and encouragement.

\appendix 

\section{Derivation of Correlation functions}

The following formula is used in the calculations of the correlation functions below and in the main text.
\begin{eqnarray}
P_{\vec{q}}^{\alpha \delta} P_{\vec{q}}^{ \beta \nu}  q^{\gamma} q^{\sigma} \mathcal{L}_{\delta \gamma \nu \sigma}
= P_{\vec{q}}^{\alpha \beta}  q^2.
\label{Formula2} 
\end{eqnarray}

We derive the correlation functions in the steady state up to the leading order of the active stress. The dynamic correlation of the active stress is  given from eq. (\ref{eqQ}) in terms of the Fourier components by 
\begin{eqnarray}
\langle Q^{\alpha \beta}_{\vec{q} \omega} Q^{\gamma \delta}_{-\vec{q} -\omega} \rangle_{st}=  \frac{2\gamma}{\omega^2+\kappa(q)^2}\mathcal{L}_{\alpha \beta \gamma \delta}.
\label{CoQw} 
\end{eqnarray}
Carrying out the integration over $\omega$ gives us eq. (\ref{Qeq}). 
The Fourier transform with respect to time is defined by 
\begin{eqnarray}
B_{\omega}=\int_{\infty}^{\infty}dt B(t) e^{\i\omega t}.
\label{eqomega}
\end{eqnarray}

Here we make a remark on the velocity correlation in equilibrium.
The first term on the right hand side of eq. (\ref{eqv}) can be represented in terms of  the velocity field $\vec{u}$ that has no constraint of incompressibility, that is,
\begin{eqnarray}
\eta_0 q^2 v_{\vec{q}}^{\alpha}=\eta_0 q^2 P_{\vec{q}}^{\alpha \beta} \frac{\delta F_u}{\delta u_{-\vec{q}}^{\beta}}
\label{u}
\end{eqnarray}
with $F_u =(1/2) \int_{\vec{q}} u^{\alpha}_{\vec{q}}u^{\alpha}_{-\vec{q}}$.

The equal-time correlation function for concentration fluctuations is derived as follows. First we solve formally eq. (\ref{eqv}) by putting $\partial v^{\alpha}/\partial t=0$. Substituting it into eq. (\ref{eqc}) gives us
\begin{eqnarray}
\frac{\partial c_{\vec{q}}}{ \partial t} = -\Gamma_c^R(q) c_{\vec{q}} +w_{\vec{q} }(t) +\tilde{\zeta}_{\vec{q} }(t) ,
\label{eqRc}
\end{eqnarray}
where
\begin{eqnarray}
w_{\vec{q} }(t) &=& i \int_{\vec{k}} \frac{ (q^{\alpha} -k^{\alpha})} {\eta_0 k^2} c_{\vec{q}-\vec{k}}(t) h^{\alpha}_{\vec{k}}(t)   .
\label{w} 
\end{eqnarray}
The random noise $\tilde{\zeta}_{\vec{q} }(t)$ obeys $\langle \tilde{\zeta}_{\vec{q} }(t) \rangle =0$ and 
\begin{eqnarray}
\langle \tilde{\zeta}_{\vec{q}}(t)\tilde{\zeta}_{-\vec{q}}(t') \rangle  &=& 2\lambda^R(q) q^2 \delta(t-t') .
\label{zetacc}
\end{eqnarray}
We have taken into account the nonlinear hydrodynamic effects through the renormalized  $\lambda^R(q)$ and $\Gamma_c^R(q) $. These are given in eqs. (\ref{mobR}) and (\ref{Renorc}) in Appendix C.
 The correlation function $  \chi^{st}_{\vec{q}}$ is obtained from the solution of eq. (\ref{eqRc}) as
\begin{eqnarray}
 \chi^{st}_{\vec{q}}- \chi^{e}_{\vec{q}} &=&   \int ^{\infty}_{-\infty} \frac{d {\omega}}{2\pi}
 \frac{   \langle w_{\vec{q}, \omega} w_{-\vec{q}, -\omega}\rangle_{st} }{\omega^2+(\Gamma_c^R(q))^2}.
\label{eqCorC}
\end{eqnarray}
This is first order of the active stress and second order of the hydrodynamic interactions.
Since there is no linear coupling between the concentration and the active stress, we may apply a decoupling approximation  such that
 \begin{eqnarray}
\langle w_{\vec{q}}(t)   w_{-\vec{q} }(t') \rangle_{st} &=& q^{\alpha} q^{\beta} \int_{\vec{k}} 
\langle c_{\vec{q}-\vec{k}} (t)  c_{-\vec{q}+\vec{k}}(t')  \rangle_{st}         
\langle h^{\alpha}_{\vec{k}}(t)  h^{\beta}_{-\vec{k}}(t')  \rangle_{st} 
 \frac{1}{(\eta_0 k^2)^2}.
\label{cgcg}
\end{eqnarray}
Fourier transform with respect to time yields
 \begin{eqnarray}
\langle w_{\vec{q} \omega} w_{-\vec{q}-\omega}\rangle_{st} 
&=& 
q^{\alpha} q^{\beta} \int_{\vec{k}} 
 \chi^{st}_{\vec{q}-\vec{k}}        
\langle h^{\alpha}_{\vec{k}}  h^{\beta}_{-\vec{k}}  \rangle_{st} 
 \frac{1}{(\eta_0k^2)^2} \frac{2(\Gamma_c^R(\vec{q}-\vec{k})+ \kappa(\vec{k}))}{\omega^2 + (\Gamma_c^R(\vec{q}-\vec{k}) + \kappa(\vec{k}))^2}.
\label{cgcg2}
\end{eqnarray}
Substituting this into eq. (\ref{eqCorC}) and performing the integral over $\omega$, we obtain eq. (\ref{CorC}).
The formula
\begin{eqnarray}
\int_{-\infty}^{\infty} \frac{d\omega}{2\pi} \frac{1}
{(\omega^2+X^2)(\omega^2+Y^2)}=\frac{1}{2XY(X+Y)}
\label{eqform}
\end{eqnarray}
has been used.

The correlation of velocity fluctuations is calculated as follows. The solution of eq. (\ref{eqv}) gives us
\begin{eqnarray}
\psi(\vec{q})^{\alpha \beta}_{st} - \psi(\vec{q})^{\alpha \beta}_{e} =
\int_{-\infty}^{\infty} \frac{d\omega}{2\pi} \frac{\langle h^{\alpha}_{\vec{q}, \omega}h^{\beta}_{-\vec{q}, -\omega}\rangle_{st}}
{\omega^2+(\eta_0 q^2)^2},
\label{eqCorv}
\end{eqnarray}
where we have ignored the passive stress tensor term. Its contribution to (\ref{eqCorv}) is found to be higher than second order of the hydrodynamic interactions apart from the renormalization of $\eta_0$, which is mentioned at the end of section V.
Since $h^{\alpha}_{\vec{q}}(t)$ undergoes a linear relaxation with the relaxation rate $\kappa(q)$ as eq. (\ref{eqh}), we have
\begin{eqnarray}
\langle h^{\alpha}_{\vec{q}, \omega}h^{\beta}_{-\vec{q}, -\omega}\rangle_{st}=\langle h^{\alpha}_{\vec{q}}h^{\beta}_{-\vec{q}}\rangle_{st} \frac{2\kappa(q)}
{\omega^2+\kappa(q)^2}.
\label{eqhh}
\end{eqnarray}
Similarly
\begin{eqnarray}
\psi(\vec{q}, \omega)^{\alpha \beta}_e =   \langle v^{\alpha}_{\vec{q}, \omega}v^{\beta}_{-\vec{q}, -\omega}\rangle_{e}= \frac{2\eta_0 q^2 P^{\alpha \beta}_q}
{\omega^2+(\eta_0 q^2)^2}.
\label{eqvv}
\end{eqnarray}
Equations (\ref{eqCorv}) and (\ref{eqhh}) lead to eq. (\ref{Corv}) after integration over $\omega$.

\section{Property of $\chi^{st}_{\vec{q}}$ }

It seems impossible to solve exactly the integral equation  (\ref{CorCa}) for $\chi^{st}_{\vec{q}}$. Here we employ an expansion in terms of the strength of the active stress. That is, we replace $\chi^{st}_{\vec{q}}$ in the integrand by  $\chi^{e}_{\vec{q}}$ so that 
\begin{eqnarray}
 \chi^{st}_{\vec{q}}&=&  \chi^{e}_{\vec{q}}(1  + \delta \chi(q)  ),
 \label{CorCaapp}
\end{eqnarray}
where
\begin{eqnarray}
 \delta \chi(q)  &=& \frac{ q^{\alpha} q^{\beta}}{ \lambda^R(\vec{q}) q^2}         \int_{\vec{k}} 
\chi^{e}_{\vec{q}-\vec{k}}         
P^{\alpha \beta}_{\vec{k}}
 \frac{\gamma k^2}{(\eta_0k^2)^2  (\kappa(\vec{k}))^2}.
\label{Cordelta}
\end{eqnarray}
In this derivation the relations (\ref{Qeq}) and (\ref{hhcor}) are taken into account.
The renormalized mobility $ \lambda^R(\vec{q})$ is defined by eq. (\ref{mobR}) in Appendix C.
When $\xi \gg a$, we may approximate  $\kappa(k) \approx 1/a^2$.
In the limit $q\xi \ll 1$, the $q$-dependence of $\chi^{e}_{\vec{q}-\vec{k}}$ is ignored to yield
\begin{eqnarray}
 \delta \chi(q)  &=& \frac{ \hat{\gamma} \xi}{4 \pi   \eta_0 \lambda^R(q)}  .    
 \label{deltall}
\end{eqnarray}
In the opposite limit $q\xi \gg 1$, $\chi^{e}_{\vec{q}-\vec{k}}$ is approximated as $1/q^2$ so that
\begin{eqnarray}
 \delta \chi(q)  &=& \frac{ \hat{\gamma} }{8 \pi   \eta_0 a \lambda^R(q) q^2}      ,
 \label{deltbb}
\end{eqnarray}
where $\hat{\gamma}$ has been defined by (\ref{hatgamma}) in the main text.
Up to $O(\hat{\gamma})$, we may approximate $\lambda^R(q) \approx \lambda_e^R(q)$  
where $\lambda_e^R(q)$ is the mobility near equilibrium \cite{Kawasaki}
\begin{eqnarray}
\lambda_e^R(q)  \equiv \frac{q^{\alpha}q^{\beta}}{q^2}\int_{\vec{k}} T^{\alpha \beta}_{\vec{k}}\chi^{e}_{\vec{q}-\vec{k}}
= \frac{\xi}{8\pi \eta_0} \frac{1}{(q\xi)^2} \Big [ 1+ (q\xi -\frac{1}{q\xi})\arctan(q\xi)\Big ].
\label{mob6}
\end{eqnarray}
This behaves as
\begin{eqnarray}
\lambda_e^R(q) &=& \frac{\xi }{6\pi \eta_0} ~~~~\mathrm{for}   ~~~q \rightarrow 0 ,
 \label{Lambdaasy1} \\
\lambda_e^R(q) &=& \frac{1}{16\eta_0 q} ~~~\mathrm{for }~~q \rightarrow \infty,
 \label{Lambdaasy2}
\end{eqnarray}
Since the bare mobility $\lambda_0$ is negligible near the critical point, we have ignored it in  $\lambda_e^R(q)$.
From (\ref{deltall}) and (\ref {Lambdaasy1}), and (\ref{deltbb}) and (\ref{Lambdaasy2}),  we find that the asymptotic behavior of the correction $\delta \chi(q)$ takes the form of eqs. (\ref{deltss}) and (\ref{deltgg}) in the main text.

\section{Derivation of Mobility }

The basic set of equations (\ref{eqc}), (\ref{eqv}) and (\ref{eqQ}) indicates that renormalization of the mobility and the shear viscosity due to the hydrodynamic interactions $\nabla^{\alpha} (v^{\alpha} c)$ and $\nabla^{\beta} \sigma^{\alpha \beta}$ is not directly influenced by the active stress up to the second order of the interaction strength. 
The effect of the active stress enters only through the correlations $\chi^{st}_{\vec{q}}$ and $\psi_{st}^{\alpha \beta}(\vec{q})$.
Therefore the renormalization procedure is the same as the known one \cite{KG} except that  the average is taken in the non-equilibrium steady state. 

Under the condition (\ref{RexVC}), we put $\partial v^{\alpha}/ \partial t=0$ in eq. (\ref{eqv}) and retain only the passive stress term (\ref{gstress}). Substituting the solution into  $j^{\alpha}(\vec{r}, t) \equiv v^{\alpha} c$, we obtain the terms proportioal to $X(\vec{r}', t)$, which are written   in terms of Fourier components as
\begin{eqnarray}
-q^2X_{\vec{q}}\Big[ \lambda_0 \delta_{\alpha \beta} + \frac{q^{\alpha}q^{\beta}}{q^2} \int_{\vec{k}}  \chi^{st}_{\vec{q}-\vec{k}} T^{\alpha \beta}_{\vec{k}} \Big].
\label{J}
\end{eqnarray}
We have used the fact that $k^{\beta}T^{\alpha \beta}_{\vec{k}}=0$ and a decoupling (or pre-averaging) approximation for the concentration fluctuations. 
Comparing with (\ref{DefM}), the mobility is identified as
\begin{eqnarray}
\lambda^R(q) = \lambda_0  +\lambda(q)_{\mathrm{Def}}. 
\label{mobR}
\end{eqnarray}
where the form of $\lambda(q)_{\mathrm{Def}}$ is shown in (\ref{Rmob2}) in the main text.
The renormalized relaxation rate reads
\begin{eqnarray}
\Gamma_c^R(q)=\frac {\lambda^R(q)q^2}{\chi^{e}_{\vec{q}}}  .   
\label{Renorc}
\end{eqnarray}

The correlation function that appears in the Green-Kubo relation is given by (\ref{GKc}) with (\ref{CC}).
Fourier transform of $C^{\alpha \beta}(\vec{r}, t)$ is expressed as
\begin{eqnarray}
C^{\alpha \beta}_{\vec{q} \omega} &=& 
  \int_{\vec{k}} \chi^{st}_{\vec{q}-\vec{k}} \psi(\vec{k}, \omega)^{\alpha \beta}_{st}   \nonumber \\
  &=& 
  \int_{\vec{k}} \chi^{st}_{\vec{q}-\vec{k}} \psi(\vec{k}, \omega)^{\alpha \beta}_{e} + \delta C^{\alpha \beta}_{\vec{q} \omega} ,
\label{mob0}
\end{eqnarray}
where
\begin{eqnarray}
\delta C^{\alpha \beta}_{\vec{q} \omega} &=& 
  \int_{\vec{k}} \chi^{st}_{\vec{q}-\vec{k}} \Big[\psi(\vec{k}, \omega)^{\alpha \beta}_{st} - \psi(\vec{k}, \omega)^{\alpha \beta}_{e}\Big]  .
\label{mob01}
\end{eqnarray}
Substitution of eqs. (\ref{eqCorv}) and (\ref{eqhh}) leads to
\begin{eqnarray}
\delta C^{\alpha \beta}_{\vec{q} \omega} &=& 
  \int_{\vec{k}} \chi^{st}_{\vec{q}-\vec{k}}\frac{2\kappa(k)\langle h^{\alpha}_{\vec{k}}  h^{\beta}_{-\vec{k}} \rangle_{st}}
  {( \omega^2 + (\eta_0k^2)^2)(\omega^2 +\kappa(k)^2)}   .
  \label{mob02}
\end{eqnarray}
Taking the limit $\omega \rightarrow 0$, we obtain the Green-Kubo representation for the mobility
\begin{eqnarray}
 \lambda(q)_{\mathrm{GK}} &=& \frac{1}{2} \lim_{\omega \rightarrow 0}  \frac{q^{\alpha}q^{\beta}}{q^2}C^{\alpha \beta}_{\vec{q} \omega}.
\label{mobGK}
\end{eqnarray}
We may split $ \lambda(q)_{\mathrm{GK}}$ into two parts in accord with (\ref{mob0})  as represented in (\ref{mob1}).
For comparison, we here write down the expression obtained by the integration over $\omega$
\begin{eqnarray}
 \int_{\omega}\delta C^{\alpha \beta}_{\vec{q} \omega} &=& 
  \int_{\vec{k}}\frac{\chi^{st}_{\vec{q}-\vec{k}}\langle h^{\alpha}_{\vec{k}}  h^{\beta}_{-\vec{k}} \rangle_{st}}
  { \eta_0k^2( \eta_0k^2 +\kappa(k))}   .
  \label{mobGK2}
\end{eqnarray}

\section{Derivation of shear viscosity }

The renormalization of the shear viscosity is performed by the following steps. First we symmetrize the stress tensor term in eq. (\ref{eqv}) as \cite{Kawasaki}
 \begin{eqnarray}
 \Big((\nabla^{\alpha}c) \frac{{\delta F}}{\delta c} \Big )_{\vec{q}}= 
  \int_{\vec{k}}  V^{\alpha}(\vec{q}, \vec{k})  c_{\vec{q}-\vec{k}} c_{\vec{k}},
 \label{syst}
\end{eqnarray} 
where
 \begin{eqnarray}
V^{\alpha}(\vec{q}, \vec{k}) = 
 \frac{1}{2}  P^{\alpha \gamma}_{\vec{q}} (ik^{\gamma}) \Big (\frac{1}{\chi^{e}_{\vec{q}-\vec{k}}}-  \frac{1}{\chi^{e}_{\vec{k}}}  \Big ).
 \label{syst2}
\end{eqnarray} 
Nest, we solve eq. (\ref{eqc})  by a perturbation expansion with respect to the hydrodynamic term $\nabla^{\alpha} (c v^{\alpha})$. The first order solution is substituted into the stress tensor term in eq. (\ref{eqv}) to make it proportional to $\vec{v}$.  In this way the renormalization of $\eta$ is achieved as (\ref{Rvis}).

Nest we calculate the correlation function of the passive stress tensor. Since the distribution function of concentration fluctuations is  Gaussian, we have
\begin{eqnarray}
\eta(\vec{r}-\vec{s})_{\mathrm{Cor}} &=& \int_0^{\infty}dt   \langle \nabla^{x}c(\vec{r}, t) \nabla^{y}c(\vec{r}, t)  \nabla^{x}c(\vec{s}, 0) \nabla^{y}c(\vec{s}, 0) \rangle_{st}  \nonumber \\
&=& 2\int_0^{\infty}dt   \langle \nabla^{x}c(\vec{r}, t)\nabla^{x}c(\vec{s}, 0) \rangle_{st} \langle \nabla^{y}c(\vec{r}, t)  \nabla^{y}c(\vec{s}, 0) \rangle_{st}.
\label{visCor}
\end{eqnarray}
The Fourier transformation and integration over time lead to eq. (\ref{visCor2}).

We prove $\eta(q)_{\mathrm{Def}} =\eta(q)_{\mathrm{Cor}}$ in the limit $q \rightarrow 0$. Equation (\ref{vis1}) contains the integral over the angle of $\vec{k}$ such that
\begin{eqnarray}
2\int d\Omega P_{\vec{q}}^{\alpha \gamma}k^{\beta} k^{\gamma}(\vec{q} \cdot {\vec{k}})^2=\frac{8}{15} q^2 k^4 P^{\alpha \beta}_{\vec{q} },
\label{aveO1}
\end{eqnarray}
where $\Omega$ denotes the solid angle. We note that the term $P^{\alpha \beta}_{\vec{q} } $  in    (\ref{aveO1})      can be replaced by $\delta_{\alpha \beta}$ since it operates to $v^{\beta}$ and $q^{\beta}v^{\beta}_{\vec{q}}=0$.
A similar integral in eq. (\ref{visCor2}) for $\eta(q)_{\mathrm{Cor}}$ is
\begin{eqnarray}
2\int d\Omega (k^{x})^2 (k^{y})^2=\frac{8}{15}  k^4 .
\label{aveO2}
\end{eqnarray}
These two expressions prove that $\eta(q)_{\mathrm{Def}} =\eta(q)_{\mathrm{Cor}}$. In the derivation of (\ref{aveO1}) and 
 (\ref{aveO2}), we have utilized the formula
\begin{eqnarray}
\int d\Omega k^{\alpha} k^{\beta} k^{\gamma} k^{\delta}  =\frac{4k^4 }{15}  [\delta_{\alpha \beta}\delta_{\gamma \delta}+
\delta_{\alpha \gamma}\delta_{\beta  \delta} +\delta_{\alpha \delta}\delta_{\beta  \gamma } ].
\label{Oformula}
\end{eqnarray}
Before closing this Appendix, we make a short remark that taking the limit $q \rightarrow 0$ is not a serious limitation of the theory since, as mentioned at the end of section V, the non-locality of the renormalized shear viscosity is known to be very weak \cite{Halperin}.

\section{Entropy production rate for velocity degrees of freedom}

Since no coupling between different Fourier modes appears in the course of calculation of $\dot{S}(q)_v $, we may assume $\vec{q}=(0, 0, q^z)$, without loss of generality, so that the operator $ P^{\alpha \beta}_{\vec{q}}$ has finite components only for $P^{xx}=P^{yy}=1$, Therefore we replace $ P^{\alpha \beta}_{\vec{q}}$ by a $2 \times 2$ unit matrix $I^{\alpha \beta}$.
Accordingly we introduce transverse two-component vectors denoted by $\hat{v}^{\alpha}_{\vec{q}}$ and $\hat{\zeta}^{\alpha}_{v, \vec{q}}$. As a consequence, eqs. (\ref{eqzetav}), (\ref{veq}) and (\ref{Corv}) are written, respectively as
\begin{eqnarray}
\langle \hat{\zeta}_{v, \vec{q}}^{\alpha}(t) \hat{\zeta}_{v, -\vec{q}}^{\beta}(s) \rangle &=& 2\eta_0 q^2 I^{\alpha \beta}  \delta(t-s),
\label{hatzetav} \\
\langle \hat{v}^{\alpha}_{\vec{q}} \hat{ v}^{\beta}_{-\vec{q}}\rangle_{eq} =\hat{\psi}(q)^{\alpha \beta}_{e} &=& I^{\alpha \beta},
\label{hatveq} \\
\hat{\psi}(q)^{\alpha \beta}_{st} - \hat{\psi}(q)^{\alpha \beta}_{e} &=& I^{\alpha \beta}
\frac{\langle Q^{xy}_{\vec{q}} Q^{xy}_{-\vec{q}}\rangle_{st}}
{\eta_0 [\eta_0 q^2+\kappa(q)]}.
\label{hatCorv}
\end{eqnarray}
Entropy production rate can be written in terms of these variables as
\begin{eqnarray}
\dot{S}(q)_v &=&  \eta_0  q^2  (I^{-1})^{\alpha \beta} \langle \Big( \hat{v}^{\alpha}_{\vec{q}} + I^{\alpha \gamma}\frac{ \delta \ln \mathcal{P}^v_{st}}{\delta \hat{v}^{\gamma}_{\vec{q}}}\Big) \hat{v}^{\beta}_{-\vec{q}},
\rangle_{st}
\label{hatepr1}
\end{eqnarray}
where $\mathcal{P}^v_{st}$ is the steady state distribution 
\begin{eqnarray}
\mathcal{P}^v_{st}= 
\mathcal{N}_v \exp[ - \frac{1}{2} \int_{\vec{q}}\Big[ (\hat{\psi}(q)^{-1})^{\alpha \beta}_{st}  \hat{v}^{\alpha}_{\vec{q}}\hat{v}^{\beta}_{-\vec{q}}   \Big]
\label{Pst}
\end{eqnarray}
with  $\mathcal{N}_v $ a normalization constant.
It follows that
eq. (\ref{hatepr1}) can be written as
\begin{eqnarray}
\dot{S}(q)_v &=&  \eta_0  q^2  (I^{-1})^{\alpha \beta} \Big( \hat{\psi}(q)_{st}^{\alpha \beta} -\hat{\psi}(q)_{e}^{\alpha \beta} \Big).
\label{epr4}
\end{eqnarray}
Substitution of (\ref{hatCorv})  and the fact that $ (I^{-1})^{\alpha \beta}  I^{\alpha \beta} =2$ give us eq. (\ref{eprV2}) in the main text.


\begin{thebibliography}{10}
\bibitem{footnote}
The integration with respect to $\vec{q}$ in eq. (\ref{epr0}) is strongly divergent unless an upper cutoff is introduced. This is an inherent property of a field theoretic stochastic model having continuously infinite degrees of freedom.
\end{thebibliography}
\end{document}